%% file: main.tex
\pdfoutput=1
\documentclass[sigconf,nonacm]{aamas} %

\usepackage{balance}

\usepackage{graphicx} %
\usepackage{amsmath}
\usepackage{algorithm}
\usepackage{algorithmicx}
\usepackage{algpseudocode}
\usepackage{hyperref}
\usepackage{url}
\usepackage[capitalize, nameinlink, noabbrev]{cleveref}
\usepackage{color}
\usepackage{xcolor}
\usepackage{soul} %

\input{commands}
\setcopyright{none}
\AtBeginDocument{%
  \fancypagestyle{standardpagestyle}{%
    \fancyhf{}%
    \fancyfoot[C]{\footnotesize\thepage}}%
  \fancypagestyle{firstpagestyle}{%
    \fancyhf{}%
    \fancyfoot[C]{\footnotesize\thepage}}%
  \pagestyle{standardpagestyle}}

\title[Quiet Multi-Agent Systems]{Quiet Multi-Agent Systems via Predictive World Modeling and Selective Communications}

\author{Anthony Goeckner}
\affiliation{
  \institution{Northwestern University}
  \city{Evanston, IL}
  \country{United States}}
\email{anthony@goeckner.org}

\author{Justin Yao Liu}
\affiliation{
  \institution{University of California}
  \city{Berkeley, CA}
  \country{United States}}
\email{justinliu1119@berkeley.edu}

\author{Zhian Ruan}
\affiliation{
  \institution{Stanford University}
  \city{Stanford, CA}
  \country{United States}}
\email{ariaruan@stanford.edu}

\author{Alessandro Pinto}
\affiliation{
  \institution{NASA Jet Propulsion Laboratory}
  \city{Pasadena, CA}
  \country{United States}}
\email{alessandro.pinto@jpl.nasa.gov}

\author{Qi Zhu}
\affiliation{
  \institution{Northwestern University}
  \city{Evanston, IL}
  \country{United States}}
\email{qzhu@northwestern.edu}

\begin{abstract}
    For a multi-agent system to achieve global objectives, agents must coordinate their actions amongst themselves. Existing methods often use extensive inter-agent communication to achieve this or rely on accurate knowledge of the global system state. However, communication can often be expensive or even carry risk. Therefore, we aim to achieve decentralized multi-agent/multi-robot cooperation in a partially observable environment using only limited communications when needed. To this end, we design a predictive world model which is capable of uncertainty quantification, and we use this model to effectively communicate and reach objectives. We call this predictive, minimally-communicative system a Quiet Multi-Agent System~(QMAS).
\end{abstract}


\begin{document}

\maketitle

\section{Introduction}
\label{sec:introduction}
We address the joint ontic-epistemic decision-making problem, namely, the joint selection of ontic actions that change the physical state of the world and epistemic actions that change an agent's information or knowledge state \cite{bolander2011epistemic,veiga2023}. This is an important problem in multi-agent systems for several reasons. There are tasks that require different agents to cooperate. For example, in rescue operations carried out by heterogeneous teams, some agents equipped with advanced sensing will be tasked with searching for survivors, while others will be tasked with evacuating them. The various search agents may also need to cooperate to avoid spending time in areas that have already been surveyed. Communication is, therefore, essential and often challenges the design and performance of the system \cite{amigoni2017multirobot, gielis2022critical}. Knowledge sharing, in general, is essential for performance and safety enhancement of a multi-agent system. When the application demands for agents to compute coordinated plans, the quality of these plans depends on how much the agents know about the environment in regions of the state space that might be outside of their direct knowledge \cite{goldman2004}. This additional knowledge can be provided by others who have fresh experience in those regions.

Knowledge sharing is achieved through communicative acts. An agent can decide to send or request information to or from another agent. The completion of a communicative act changes the state of knowledge of an agent. An agent needs to answer the typical questions: when to communicate, what to communicate, and to whom \cite{singh2018learning,pmlr-v97-das19a,kim2019learning}. The answers to these questions depend on the goals of the system and on how the state of knowledge of an agent influences its decisions. In this paper, we are mainly concerned with an optimal decision regarding when to communicate a fixed message to other agents.

There are reasons to minimize communication actions among agents. Communication resources are not always abundant especially for resource constrained devices such as spacecraft and rovers \cite{taranta_warfighting_2023}. Also, wireless communication may be restricted due to visibility constraints, or requirements to remain undetectable for a period of time. Thus, there is an important optimization problem to be solved which is to minimize the total amount of communication while achieving the goals of the system in a reasonably optimal way. We call the jointly optimized outputs ontic actions and communication actions. Together, we call this onto-epistemic decision making.

We first propose an architecture of a learning-based onto-epistemic planning agent. The architecture follows the typical observe-orient-decide-act (OODA) loop: observations from the physical world, and messages received from the input communication channels are fused to produce a state estimation together with uncertainty estimates. This information is encoded into a latent space and used by a policy to decide both ontic and communication actions. We use a training environment for different applications where the agent can learn both the estimator and the policy to best achieve its goals. Notice that we learn both components together, and that the policy decides jointly the ontic and epistemic actions. We use a patrolling scenario as a case study in which multiple agents must cooperate to achieve their goals.

In summary, the contributions of this work include: (1) a diffusion-based world model that estimates the global state from sparse local observations and received messages, with ensemble-based uncertainty quantification; (2) two uncertainty-aware communication mechanisms, a learned Boolean request and a learned uncertainty threshold, trained jointly with the ontic policy; and (3) an evaluation on a leader-follower tracking problem and a multi-robot patrolling benchmark.

\section{Related Works}
Event-triggered control and communication \cite{nowzari2019event,peng2018survey} transmit only when a state-dependent condition is met, but assume dynamical systems with well-characterized dynamics. We target the case in which the dynamics are learned, and in which the decision to communicate accounts for both the agent's uncertainty and the effect of communication on the ontic actions it selects.

Exact decision-theoretic formulations that jointly reason over decentralized actions, partial information, and communication can be computationally prohibitive, with general decentralized decision problems exhibiting high worst-case complexity \cite{goldman2004}. Learning-based methods provide an alternative approach in which communication strategies can be optimized jointly with agents' task policies. Existing multi-agent reinforcement learning approaches to communication show that communication and task policies can be learned jointly from task reward \cite{Foerster2016,singh2018learning,pmlr-v97-das19a}. However, most treat communication primarily as a learned message-passing mechanism: learning representations, gating communication, allocating communication opportunities, or selecting recipients. Our objective is instead to formulate communication explicitly as an epistemic action within the agent's decision problem, whose value arises from how the resulting change in the agent's information state affects subsequent ontic decisions, with the ultimate goal to minimize the number of messages sent over the network to achieve a certain goal.

\subsection{Global State Estimation in Partially Observable Environments}
\label{sec:related-state_estimation}

Much of the existing literature related to global state estimation is in the area of consensus algorithms, where agents are trying to achieve consensus on some state in distributed fashion. This is typically performed using many rounds of communication. For example, see works such as \cite{li_distributed_2024-1, habibi_pipelined_2015}. Many average consensus algorithms, such as \cite{xiao2006distributed,avrachenkov2011Wireless, schwarz2013, ridgley2020private}, do not explicitly consider communication disturbances. Much attention has been given to works focusing on robustness to communication disturbances, such as \cite{kar_distributed_2009, ren_consensus_2005,leblanc_resilient_2013,hadjicostis_robust_2016}, but these methods in general still require significant communication resources and typically many iterations until convergence.

The concept of fully-differentiable \textit{world models} was popularized in recent years by a series of works by Schmidhuber, Ha, et al., culminating with work on generative world modeling for reinforcement learning environments, in which agents may be trained using generated world representations \cite{schmidhuber_making_1990, ha_world_2018}. Later work by \citeauthor{deisenroth_pilco_2011} created the PILCO approach, which learns a probabilistic dynamics model for the world using Gaussian processes, but assumes complete environment knowledge and scales poorly to larger problems \cite{deisenroth_pilco_2011}. The Dreamer framework, developed by Hafner et al. across a series of papers from 2019 to 2025, builds world models of the environment which are used to train agents using reinforcement learning in a sample-efficient manner. The world model itself is created as an encoder-decoder structure which learns environment dynamics via sequence models. The world model is only used at training time, not at inference time. \cite{hafner_dream_2019, hafner_learning_2019, hafner_mastering_2020, hafner_mastering_2025}

Beginning with work by Janner et al. in 2022, diffusion world models began to see usage at inference time, rather than at training time, for agent planning. In that work, Janner et al. train a diffusion model on trajectories of states and actions. They then constrain initial and goal states, and allow the diffusion model to ``inpaint'' a trajectory \cite{janner_planning_2022}. A 2024 paper by Xu et al. uses a diffusion world model to first predict unobserved state before feeding that prediction into the policy \cite{xu_beyond_2024}. However, it does not handle communication. Further work by Wang et al. details a method of using diffusion models to create a global state estimate, and provides an analysis of certain properties of diffusion models in relation to global state estimates. However, their approach only accounts for local observations, not communicated data \cite{wang_diffusion_2025}.

\subsection{Diffusion Probabilistic Models}
Diffusion probabilistic models were first introduced by Sohl-Dickstein et al. in their 2015 paper \cite{sohl-dickstein_deep_2015} and were improved by Ho et al. with the advent of denoising diffusion probabilistic models (DDPMs) \cite{ho_denoising_2020}. There are two distinct processes involved. The first, known as the ``forward'' or ``diffusion'' process, corrupts an input distribution by gradually adding Gaussian noise. The second process, known as the ``reverse'' or ``denoising'' process, is a generative process that estimates the mean and variance of the added Gaussian distribution (noise). This reverse process allows noise to then be gradually removed from the output distribution, providing an output from the same distribution as the input. A great improvement to DDPMs was later provided by Song et al. with the creation of denoising diffusion implicit models (DDIMs), which use the same training process as DDPM but have much faster inference \cite{song_denoising_2022}.

\section{Basic Problem Formulation}
\label{sec:qmas-formulation}
We formulate the basic problem as a decentralized partially observable Markov decision process (Dec-POMDP) \cite{bernstein_complexity_2002}, represented by a tuple $\langle \setagents, \spacestate, \fntransition, \spaceaction, \fnreward, \fnobservationprob, \spaceobservation, \varrewarddiscount \rangle$. This formulation is especially realistic because of its treatment of the state space as only partially observable.
In the following, we describe each component of this Dec-POMDP tuple.

\paragraph{Agents and State}
The set $\setagents$ is a finite set of agents.
We define the system state space $\spacestate$ for the motivating scenario in \cref{sec:qmas-scenario}.

\paragraph{Actions}
The action space $\spaceaction = \prod_{i \in \setagents} \spaceaction_i$ is composed of agent action spaces that are defined by the scenario in \cref{sec:qmas-scenario}. Each agent $i$ may take an action $\varaction_i \in \spaceaction_i$ at each time step, with a joint action $\varaction = \langle \varaction_i \rangle_{i \in \setagents} \in \spaceaction$.

\paragraph{Observations}
Since the system is \textit{partially observable}, agents cannot observe the entire system state.
Agents observe the environment through a function $\fnvisibility_i:\spacestate \rightarrow 2^\spacestate$ \cite{wooldridge_computationally_2001}, meaning that when the global state of the environment is $\varstate$, the agent only knows that the state is in the subset $\fnvisibility_i(\varstate)$.
The visible state could also go through transformations such as added noise, or other factors.
This is modeled by an additional function $\fnobserve_i:2^\spacestate \rightarrow \spaceobservation_i$ where $\spaceobservation_i$ is the space of observations of agent $i$.
Thus, if $\fnobserve_i(\fnvisibility_i(\varstate)) = \fnobserve_i(\fnvisibility_i(\varstate'))$ then the two states $\varstate$ and $\varstate'$ are indistinguishable by agent $i$.

In a probabilistic setting, observations are defined in terms of a PDF $\fnobservationprob(\varobservation | \varstate, \varaction)$ that represents the probability of jointly observing $\varobservation$ when joint action $\varaction$ has caused a transition to state $\varstate$. Each agent has its own observation PDF where $\fnobservationprob_i(\varobservation_i | \varstate, \varaction)$ is the probability of agent $i$ observing $\varobservation_i$ in state $\varstate$ after joint action $\varaction$.

Given the visibility function $\fnvisibility_i$, we can expect that for two states $\varstate$ and $\varstate'$ such that $\fnvisibility_i(\varstate) = \fnvisibility_i(\varstate')$, the observation PDFs $\fnobservationprob_i(\varobservation | \varstate, \varaction)$ and $\fnobservationprob_i(\varobservation | \varstate', \varaction)$ are the same. Thus, visibility becomes essential to tell joint states apart, and visibility can be improved by agents communicating to share their current state and action. Alternatively, if agents have models to predict the state and action of the system, then communication can be reduced.

\paragraph{Communication}
Each agent $i$ may communicate according to a per-agent communication policy $\fncomm_i : \spacestate \times \spaceaction_i \to \spacecommsaction$ in a unicast to other agents. The epistemic communication actions $\spacecommsaction$ may be included in $\spaceaction$. These are the epistemic actions $\varactioncomms_i$ of the agent. The messages sent from agent $i$ to agent $j$ are represented by $\varmessage{i}{j} \in \spacecommslanguage$, where $\spacecommslanguage$ is the communication language space. The set $\varmessagesrx{j} \subseteq \spacecommslanguage$ represents all messages received by agent $j$ from all agents.

In real systems, communication is not perfect and individual links may be capable of different service levels that vary with the system state. Agents are  nodes in a dynamic communication network $\vecnetwork = \langle \setagents, \setnetworklinks, \varnetworkqos \rangle$ where the links $\setnetworklinks \subseteq \setagents \times \setagents$ are annotated with their quality of service $\varnetworkqos : \spacestate \times \setnetworklinks \to \spacereal$, indicating probability of successful message reception.

\paragraph{Reward}
The reward function $\fnreward: \spacestate \times \spaceaction \times \spacestate \to \spacereal$ represents the reward gained by taking action $\varaction$ from state $\varstate$, resulting in state $\varstate'$.
The reward is discounted by $\varrewarddiscount$ over time. The function $\fnreward$ is unknown to the agents a-priori.

\paragraph{Agent Policy}
For each agent $i$ we define a policy $\pi_i : \spacestate \to \spaceaction_i$ that determines the ontic actions of an agent. The optimization objective is to find a joint policy $\pi = \langle \pi_i \rangle_{i \in \setagents}$ where $\pi : \spacestate \to \spaceaction$. The joint policy $\pi$ should maximize joint expected reward over the time horizon. \cite{bernstein_complexity_2002} Note that agent policies may be shared such that $\pi_i = \pi_j \enskip\forall i,j \in \setagents$.

\section{Method: Predictive Embodied World Model}
\label{sec:worldmodel}
Naturally, the best way to improve the performance of a system which relies on knowledge of the global state but only has partial information, is to increase its predictive capabilities such that it can form an accurate estimate of the true global state. The agent should be equipped with a world model capable of estimating the state given local observations and sparse observations from communication actions over time.

We generate global state estimates using a probabilistic diffusion model. Such a model must be embodied on each agent to enable independent modeling of that agent's interactions with the world and vice-versa. We now describe a method for creating this model and test it in the scenarios described  in \cref{sec:qmas-scenario}.

\subsection{Diffusion-based Global State Prediction}
\label{sec:qmas-predictor}
We use a DDIM \cite{song_denoising_2022} based on a backbone model which estimates the mean of the added Gaussian noise, allowing the noise to be removed from the trajectory (denoised). Our selection of the backbone models is conditioned on their ability to provide temporal consistency over the denoised trajectory. For this reason, different backbone models are used depending on the structure of the input data.
Our method is similar to diffusion-based planners such as the ``Diffuser'' method \cite{janner_planning_2022} in that a trajectory of states is denoised by the diffusion model.
However, we only build the trajectory from some point in the past $t-\vartrajectorywindow$ to the current time $t$, where $\vartrajectorywindow$ is the input data time window size. We also incorporate many of the findings from Lu et al., such as the exclusion of actions from the trajectory \cite{lu_what_2024}.

At each denoising step, we constrain the trajectory to sparse known state values based on observed and, if available, communicated data. The output of this denoising process will then be used by a generic policy $\pi : \spacestate \to \spaceaction$ to enable decision-making based on the current estimated global state at time $t$.

Observed and communicated data are stored for the previous $\vartrajectorywindow$ time steps. Each agent $i$ has a trajectory buffer, which stores observations $\varobservation_i(t') \in \spaceobservation_i$ and received communications $\varmessagesrx{i}(t') \subseteq \spacecommslanguage$ for times $t' \in \{t-\vartrajectorywindow, \dots, t\}$. We currently require that either $\spaceobservation_i = \spacecommslanguage = \spacestate_i \enskip\forall i \in \setagents$, or that $\spaceobservation_i$ and $\spacecommslanguage$ can be mapped to $\spacestate$. The buffer will assemble a trajectory for agent $i$ at each time step $t'$ as follows:
$$\vartrajectory_i(t') = (\mathbf{0} \overlaid \varmessagesrx{i}(t')) \overlaid \varobservation_i(t')$$
Where the $\mathbf{0}$ vector belongs to space $\spacestate$. We define the $X \overlaid Y$ operator as indicating that matrix $X$ is overlaid by matrix $Y$ in element-wise fashion such that
$$(X \overlaid Y)_{ij} = \begin{cases}
    Y_{ij} & \text{if } Y_{ij} \neq \varnothing \\
    X_{ij} & \text{otherwise}
\end{cases}$$

The result of these operations is a sparse trajectory of known data over the past $\vartrajectorywindow$ time steps. We use this known data trajectory to apply state constraints to the dense predicted trajectory during the denoising process.

The denoising process on each agent $i$ is handled by a state prediction module, the diffusion model itself. This module takes in known trajectories $\vartrajectory_i$ containing the sparse data from times $t' \in \{t-\vartrajectorywindow, \dots, t\}$ and outputs an estimate of the overall system state at the current time $\varprediction_i(t) \in \spacestate$. This process, which is similar to typical denoising as exemplified by \cite{janner_planning_2022}, constrains the output prediction using inpainting of the known trajectory. This may be seen in \cref{alg:qmas_planner}.

\begin{figure}[ht]
    \begin{algorithm}[H]
        \caption{Prediction Denoising Process}
        \label{alg:qmas_planner}
        \begin{algorithmic}[1]
            \State \textbf{Require} Diffusion model $\fnpredictor_\theta$, covariances $\Sigma^{(n)}$, number of denoising steps $N$, sparse prior trajectory $\vartrajectory$
            \State Initialize trajectory $\vartrajectory^{(N)} \sim \distribnormal(\mathbf{0}, \mathbf{I})$
            \For{$n = N \dots 1$}
                \State \small{\color{gray}$\triangleright$ \textit{Sample from diffusion model to find mean.}}
                \State $\mu^{(n)} \gets \fnpredictor_\theta(\vartrajectory^{(n)})$
                \State \small{\color{gray}$\triangleright$ \textit{Sample from normal distribution.}}
                \State $\vartrajectory^{(n-1)} \sim \distribnormal(\mu^{(n)}, \Sigma^{(n)})$
                \\
                \State \small{\color{gray}$\triangleright$ \textit{Constrain prediction $\vartrajectory^{(n-1)}$ to sparse prior trajectory $\vartrajectory$.}}
                \State $\vartrajectory^{(n-1)} \gets \vartrajectory^{(n-1)} \overlaid \vartrajectory$ \label{alg:qmas_planner:constraint}
            \EndFor
            \State \small{\color{gray}$\triangleright$ \textit{$\vartrajectory^{(0)}$ is now a complete predicted trajectory, ending in the current state $\vartrajectory^{(0)}(t)$.}}
            \State $\varprediction \gets \vartrajectory^{(0)}$
            \State \textbf{return} $\varprediction$
        \end{algorithmic}
    \end{algorithm}
\end{figure}

Inference on the diffusion model (the prediction step) is performed by following \cref{alg:qmas_planner}. Note that on line \ref{alg:qmas_planner:constraint} the model is constrained to actual observed/received values at points in time for which data is available.

The predictor is trained using the diffusion process, as implemented by the CleanDiffuser library \cite{dong_cleandiffuser_2024}. More details about training of the diffusion model are included in \cref{sec:qmas-training}.

\subsubsection{Diffusion Model Backbones}
\label{sec:qmas-predictor-backbones}
We design the diffusion-based global state predictor to handle different types of data, broadly structured into spatial graph data and dense matrix data. For best prediction performance, each of these data categories requires a different diffusion model backbone. This backbone is the actual model which estimates the mean of the unnoised trajectory given the noised trajectory, allowing the denoising \cref{alg:qmas_planner} to proceed.

For dense matrix data, we use a one-dimensional diffusion transformer backbone from \cite{dong_cleandiffuser_2024, dong_aligndiff_2024}, based on the diffusion transformer originally created by Peebles et al. in \cite{peebles_scalable_2023}. Effectively, the trajectory of $\vartrajectorywindow$ states is treated as a series of tokens and then multi-head attention is performed as in \cite{vaswani_attention_2017}.

For graph data, we use the SparseDiff GNN-based diffusion backbone from Qin et al. \cite{qin_sparsediff_2024} over the spatial (graph) dimension of the sparse prior trajectory. We then use a one-dimensional transformer over the time dimension of the trajectory. This results in a spatio-temporal state predictor for graph-based observations.

\subsection{Uncertainty Quantification}
\label{sec:qmas-uq}
For agent $i$ to use predictions for effective decision-making, its policy needs to know the quality of those predictions. In other words, how much uncertainty $\varuncertainty_i$ do those predictions contain? The process of finding this uncertainty $\fnuq : \spacestate \to \spacereal^{|\spacestate|}$ is called \textit{uncertainty quantification} (UQ), and it is integral to the overall QMAS solution.

Inspired by the promising ensemble results presented by Shu et al. \cite{shu_zero-shot_2024}, we implement a simple ensemble-based uncertainty quantification mechanism. We create $K$ diffusion-based predictors $\fnpredictor_{\theta_\varensemble} \enskip\forall \varensemble \in \{1, \dots, K\}$ with identical neural network structure. Each of these predictors is trained using different, separate data. This creates an ensemble of predictors that, given the same input data, produce slightly different outputs
$\langle \varprediction_{i,\varensemble}(t) = \fnpredictor_{\theta_\varensemble}(\vartrajectory_i) \rangle_{\varensemble=1}^{K}$.

We take the standard deviation across these outputs as the uncertainty metric, such that
\begin{equation}
    \varuncertainty_i(t) = \sqrt{\frac{1}{K} \sum_{\varensemble=1}^K (\varprediction_{i,\varensemble}(t) - \varprediction_i(t))^2}
\end{equation}
Conveniently, this provides a measure of uncertainty at each element of the prediction, allowing us to quantify the fact that certain parts of the prediction are more certain than others. For example, we likely have greater certainty in regions of $\spacestate$ with more information than in regions of $\spacestate$ with less available information.

The ensemble approach also has the added benefit of improving state estimation by taking the mean of all estimates, providing improved estimate $\varprediction_i(t) = \frac{1}{K} \sum_{\varensemble=1}^K \varprediction_{i,\varensemble}(t)$.

\subsection{Autoregression}
Much literature including \cite{janner_planning_2022} refer to trajectory diffusion models such as the one described above as non-autoregressive. This is true in a limited sense: over a \textit{single trajectory}, no autoregression is required. However, the predictor described in this paper takes a sparse trajectory of observations and communications as input. Consider the scenario where no communications are received for at least $\vartrajectorywindow$ time steps - an entire prediction window. Any portions of the trajectory $\vartrajectory_i(t')$ not existing in the observation $\varobservation_i(t')$ for all $t' \in \{t-\vartrajectorywindow, \dots, t\}$ will be dropped from the world model. This situation is not unlikely: we design the QMAS to handle extremely sparse communication scenarios. To enable the world model to retain some state information in this situation, we incorporate autoregression into the predictions.

Autoregression is performed by
carrying forward the last $\varautoregwindow$ time steps from the $\vartrajectorywindow$-long output trajectory of each predictor in the $K$-prediction ensemble. This ensures that in addition to carrying predictions forward, we also carry forward the quantified uncertainty. When performing denoising in \cref{alg:qmas_planner}, we then constrain the first $\varautoregwindow$ time steps of the trajectory to the last $\varautoregwindow$ time steps of the previous trajectory. Note that currently, all experiments use a value of $\varautoregwindow=1$, which was found experimentally to be the most successful.

\section{Leveraging the World Model for Robust MAS Coordination}
One advantage afforded by such a world model as described in \cref{sec:worldmodel} is the ability to estimate the state
of other agents. Not only does this guide an agent in its own decision-making process, but it allows the agent to assist others in their decision-making by effectively sharing information or taking useful actions. Leveraging the world model described in \cref{sec:worldmodel} in this way is what truly enables us to create quiet multi-agent systems.

\subsection{The QMAS Framework}
\label{sec:qmas-framework}
Now that the reasoning and the underlying components of the quiet multi-agent system have been laid out, we turn to describing the framework which ties them together.

The typical QMAS agent consists of two basic components: predictor and policy. The predictor is the world model. Given sparse information about the world, it predicts the world's current state. The policy makes use of this predicted state to determine next actions, including ontic actions such as movement and epistemic actions such as communication.

\begin{figure}[ht]
    \centering
    \includegraphics[width=1.0\columnwidth]{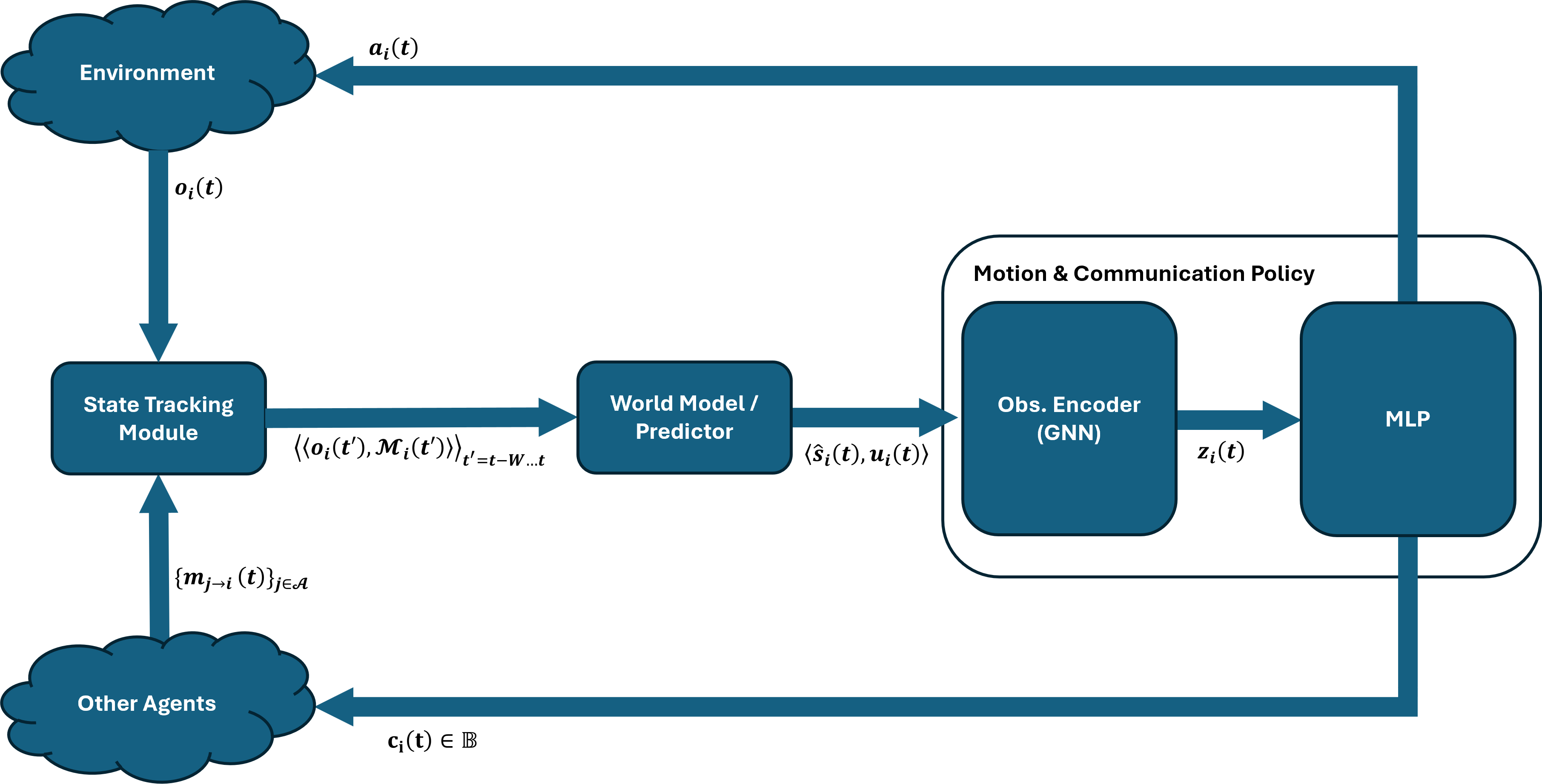}
    \caption{Overview of a quiet multi-agent system, with the predictor (``world model'') in the center.}
    \label{fig:qmas-architecture}
\end{figure}

\subsection{Uncertainty Injection \& Communication}
\label{sec:qmas-uq-injection}
One of the primary goals of quiet multi-agent systems is to \textit{reduce} communication. This is primarily effected by the prediction mechanisms described earlier in this paper. However, communication is still sometimes necessary. How is the determination made to communicate? This is where the predictor's uncertainty quantification capabilities (\cref{sec:qmas-uq}) come into play.

Rather than just providing the policy with the prediction, we also provide it with an uncertainty metric for every element of the prediction. Since the policy is trained using predicted data, including uncertainty information, the policy can learn to use this uncertainty in decision-making.

First, we focus on a simple request-based communication action space $\spacecommsaction_i = \spaceboolean$. Agent $i$ will make a Boolean decision of whether or not to request data from others. If agent $i$ requests data, all other agents $j \in \setagents$ will transmit their local observations $\varobservation_j$ to agent $i$ such that $\varmessage{j}{i}(t) = \varobservation_j(t)$.

Alternatively, agents may decide whether to communicate based explicitly on their quantified uncertainty.
The communication action space for agent $i$ is defined as $\spacecommsaction_i = \spacereal$. The agent communication action $\varactioncomms_i \in \spacecommsaction_i$ is a threshold value which affects the probability of communication based on the following formula:

\begin{equation}
    p_\text{request} = \frac{1}{1 + e^{\frac{1}{\varsharpness} \cdot (\varactioncomms_i - \bar{\varuncertainty}_i)}}
\end{equation}

where $\varsharpness$ is a temperature hyperparameter which controls the sharpness of the probability curve and $\bar{\varuncertainty}_i$ is mean of agent uncertainty $\varuncertainty_i$. A request is then automatically made by the agent if $\rho < p_\text{request}$, $\rho \sim \distribuniform(0, 1)$, and all other agents $j \in \setagents$ will transmit their local predictions and uncertainty to agent $i$ such that
$\varmessage{j}{i}(t) = \langle \varprediction_j(t), \varuncertainty_j(t) \rangle$.
In this way, the policy learns a communication threshold which is adaptive to uncertainty. As $\varsharpness \to 0$, the probability curve sharpens such that $\varactioncomms_i$ becomes a hard threshold for communication. We find experimentally that a value of $\varsharpness=0.1$ works well for balancing communication and performance. The uncertainty is also communicated to enable merging of predictions from multiple agents.

\paragraph{Merging Received Observations Using Uncertainty}
We consider the state as being represented by a vector. Different agents may observe or estimate the different components of this vector. We consider the case where the communication language is a vector of estimates of the state together with an uncertainty estimate for each component.  When multiple communication inputs and local observations arrive at an agent, these are merged with local predictions using the communicated uncertainty information.
We first find the minimum uncertainty matrix $U$, representing the agent which has lowest uncertainty in its prediction for each element of the space, on an element $k$-wise basis:

\begin{equation}
    U_k = \argmin_{j \in \{j' \in \setagents : \varmessage{j'}{i} \neq \varnothing\} \cup \{i\}} \varuncertainty_{jk} \enskip\enskip\enskip\enskip\forall k \in 1 \dots |\varprediction_i|
\end{equation}

We then update the local agent's prediction using the best available information, on an element-wise basis: $
    \varprediction_{ik} = \varprediction_{U_k k} \enskip\enskip\enskip\enskip\forall k \in 1 \dots |\varprediction_i| $. This results in the agent's prediction taking on the most certain elements of every communicated prediction, including its own.

\subsection{Training}
\label{sec:qmas-training}

The policy module is trained using the multi-agent proximal policy optimization (MAPPO) algorithm \cite{yu_surprising_2022}. This module is responsible for choosing appropriate actions given the current state. When used with the predictor, this module takes the predictor's state estimate as input. See \cref{fig:qmas-architecture} for more details.

The predictor is trained using the denoising diffusion process \cite{ho_denoising_2020}.
The original training data (ground truth state trajectories) are gradually corrupted using Gaussian noise, and a diffusion model $\fnpredictor$ is trained to represent the mean of the corrupting noise distribution.
Diffusion model loss is computed as the mean squared error between the ground truth state trajectory and the predicted trajectory.

\paragraph{Module Codependence}
These two modules are not part of the same computation graph, meaning that gradient updates do not flow between them during the backpropagation phase of the neural network optimization. However, they are intrinsically linked to each other. As described above, the predictor is trained by minimizing the loss between its predictions and the ground truth trajectories. Because we use model-free online reinforcement learning to solve this problem, there is no pre-existing dataset of trajectories with which to train the predictor. For that training, we instead rely on trajectories from the rollout buffer.
To fill this rollout buffer with useful data, we must have a workable policy. Therefore, predictor training depends on the existence of a useful policy.

Thankfully, the policy does not entirely depend upon the predictor. While the predictor is required to fill in ``missing'' data in the past trajectory, much data is always included, such as the agent's own observations. This allows the policy to be bootstrapped even when the predictor is not yet generating useful predictions.
Because of this, we are able to use state estimates from the partially-trained predictor during training of the policy and vice-versa.

\section{Evaluation Methodology}
\label{sec:qmas-evaluation}
We evaluate the performance of this QMAS framework both individually, in terms of prediction, uncertainty quantification, and communication, and overall, in terms of the motivating scenario performance metrics. In addition to the motivating scenario, patrolling, we use a simple dynamics problem described in \cref{sec:qmas-toy-problem-kf} to illustrate certain results.

Training and evaluation is performed for the simple dynamics problem and the patrolling problem using the PettingZoo multi-agent reinforcement learning framework. The training code\footnote{Environment and training code: \url{https://anonymous.4open.science/r/qmas-F404/}}
is based on that originally created by Yu et al. in \cite{yu_surprising_2022}. Training is performed over one million steps, in episodes of 150 steps each. Taking advantage of the centralized training, decentralized execution (CTDE) paradigm, all tests are evaluated using eight agents, even though they were only trained using four.

Since the environments, predictor, and policy are stochastic, all experiments are conducted over at least ten separate runs, and results are averaged across runs.

Evaluation of QMAS in the patrolling scenario is performed against the MAGEC algorithm from \cite{goeckner_graph_2024}, using the number of communications per episode and the average idleness time defined in \cref{sec:qmas-scenario} as the primary performance metrics.

\subsection{Comparison with Classical Methods}
\label{sec:qmas-toy-problem-kf}
To show the efficacy of our prediction method, we compare it against classical Kalman filtering on a simple dynamics problem. Standard Kalman filters are not designed to handle missing data or nonlinear systems. However, a modified Kalman filter, as originally created by Sinopoli et al. in \cite{sinopoli_kalman_2004}, is capable of handling missing data gracefully. As described in that paper, the modified Kalman filter handles cases of missing data by sampling input noise for the missing inputs from a normal distribution $\distribnormal(\mathbf{0}, \sigma^2 \mathbf{I})$ with variance taken as the limit of $\sigma \to \infty$. The authors note that this ``corresponds exactly to propagating the previous state when there is no observation update available at time $t$'' \cite{sinopoli_kalman_2004}.
We compare our method with this modified Kalman filter on a simple dynamics problem for ease of illustration.

\paragraph{Dynamics}
The problem involves two agents, a \textit{leader} and a \textit{follower}. The leader state is a position in $D$-dimensional space $\varposition_\mathrm{l} \in \spacereal^D$. The leader and follower's initial states are sampled from a continuous uniform distribution $\distribuniform(-b, b)^D$, where $b$ is some fixed bound on initial location. At each time step $t$, the leader applies a dynamics algorithm
to determine control $\varaction_\mathrm{l}(t) = \dot{\varposition}_\mathrm{l}(t) \in \spacereal^D$.

The leader dynamics are nonlinear due to stochastic disturbances. However, we wish to make a comparison of the QMAS predictor to a modified Kalman filter as described in \cref{sec:qmas-toy-problem-kf}. To do so, we introduce simplified dynamics matrices for the Kalman filter, which cover the linear aspects of the leader.

\paragraph{Objectives}
The goal of the follower is to match the leader's state at each time step such that $\varposition_\mathrm{l}(t)=\varposition_\mathrm{f}(t) \enskip\forall t \in \{1, \dots, \varhorizon\}$, where $\varposition_\mathrm{f} \in \spacereal^D$ is the follower state. The follower receives at each time step a reward
$$\fnreward(\varstate(t)) = -\| \varposition_\mathrm{l}(t) - \varposition_\mathrm{f}(t)\|_2.$$ The follower's actions $\varaction_\mathrm{f} \in \spacereal^D$ represent the follower's velocity. The leader and follower are both constrained to a maximum velocity such that $\|\dot{\varposition}_\mathrm{l}\|_2 \leq 1$ and $\|\dot{\varposition}_\mathrm{f}\|_2 \leq 1$.

\paragraph{Observations}
The follower's observations are not reliable, and the follower may only observe the leader's state $\varposition_\mathrm{l}(t)$ with some probability $p_o$ at each time step $t$. This visibility function results in a sparse trajectory of observations which may be used for simple evaluation of the predictor in the following section.

\subsection{Motivating Scenario: Patrolling}
\label{sec:qmas-scenario}
The patrolling scenario is simple and is based on the problem discussed in
\cite{goeckner_attrition-aware_2024},
and earlier by Portugal et al. in \cite{portugal_distributed_2013}. The environment is represented as a graph $G = \langle \setvertices, \setedges \rangle$ situated in Euclidean space such that each vertex $v \in \setvertices$ has position $\varposition_v \in \spacereal^2$. Vertices are connected by a set of edges $\setedges$.
We randomly generate graphs using different random seeds for training and for testing.

Agents must visit nodes in the generated graph with an objective of minimizing the average idleness time $$\avg{\varidleness} = \frac{\sum_{v \in \setvertices}\varidleness_v}{|\setvertices|}$$ across all nodes. Agents may only move between nodes $v$ and $w$ for which $\langle v, w \rangle \in \setedges$. For more information on the patrolling problem, please read the references indicated \cite{portugal_distributed_2013,goeckner_attrition-aware_2024}. We now situate the patrolling problem within the formulation described in \cref{sec:qmas-formulation}.

\paragraph{Patrolling State Spaces}
Patrolling state is represented as a graph such that $$\varstate(t) = \langle \setvertices, \setedges, \langle \mathbf{y}_v(t) \rangle_{v \in \setvertices}, \langle \mathbf{y}_e(t) \rangle_{e \in \setedges} \rangle$$
where $\mathbf{y}_v(t)$ describes features of node $v$ such as idleness time $\varidleness_v(t)$ and position $\varposition_v(t)$, and $\mathbf{y}_e(t)$ describes features of edge $e$ such as distance.

\begin{figure}[ht]
    \centering
    \includegraphics[width=0.5\columnwidth]{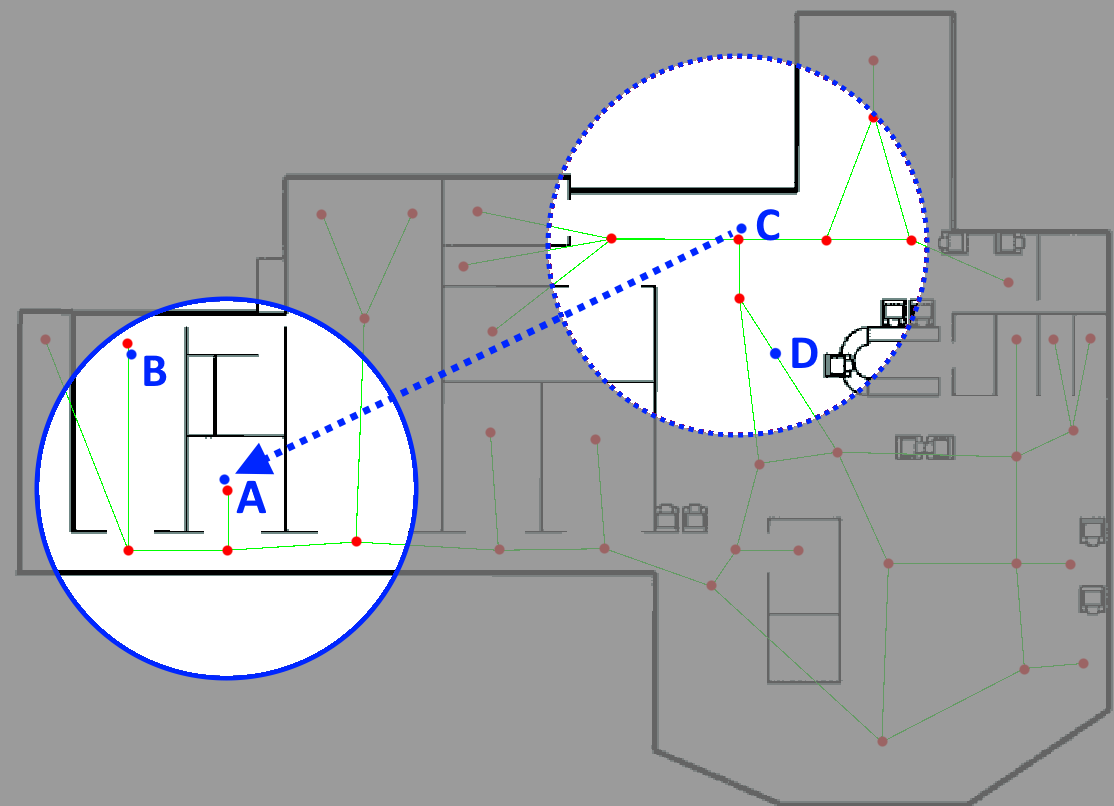}
    \caption{Example of visibility in the patrolling scenario. Agent A is able to see the area around itself via direct observation, and is also able to see the area around agent B due to communication, including agent C's position. Agents are represented as blue dots and vertices as red dots. Shading represents areas which are not visible to agent A.}
    \label{fig:qmas-patrolling-partial-obs}
\end{figure}

Visibility in the patrolling scenario is represented by a circle of radius $\mathrm{rad}$ placed around each agent's position $\varposition_i$ such that

\begin{equation}
    \label{eq:qmas-visibility}
    \fnvisibility_i = \begin{cases}
        1 \text{ if } \|\varposition_j - \varposition_i\|_2 \leq \mathrm{rad} \text{ and } j \in \setagents\\
        0 \text{ else }
    \end{cases}_{j \in \setagents \cup \setvertices}
\end{equation}

If agent $\fnvisibility_i(j)=1$, then two global states $\varstate$ and $\varstate'$ with different state of agent $j$ are distinguishable by agent $i$. This visibility is represented in \cref{fig:qmas-patrolling-partial-obs}.

\paragraph{Patrolling Communication}
Communication in the patrolling scenario is request-based. Agents have a single communication decision to make: whether to request observations from all other agents, or to not make a request. This results in a basic request space of $\spaceboolean$, which we model implicitly as an action (see below), and a response space $\spacecommslanguage = \spaceobservation$. Requests are broadcast to all agents such that the requestor will receive a response from all other agents.

However, while the basic communication mechanism is described above, we do evaluate multiple variants of this communication method which are intertwined with the QMAS uncertainty quantification mechanism. These are defined in \cref{sec:qmas-uq-injection}.

We model the communication network as fully-connected such that $\vecnetwork = \langle \setagents, \setagents \times \setagents, \varnetworkqos \rangle$ with QoS $\varnetworkqos \equiv 1$.

\paragraph{Patrolling Action Spaces}
As in \cite{goeckner_graph_2024}, movement is determined based on a neighbor-scoring approach. Communication actions as described above consist of a single Boolean decision. The action space of agent $i$ is then $\spaceaction_i = \spacereal \times \spaceboolean$.

\paragraph{Patrolling Reward Function}
Reward is assigned in the patrolling scenario according to a few simple rules. Upon visiting a node, an agent receives reward based on that node's idleness time:

\begin{equation}
    r_i(t) = \alpha \sum_{v \in \setvertices} \text{visited}(i, v, t) \frac{\varidleness_v(t)}{t} -\beta \frac{\bar{\varidleness}(t)}{t} - \lambda \cdot \text{requested}(i, t)
\end{equation}

Where $\text{visited}(i,v,t) \to \spacereal$ indicates whether agent $i$ visited node $v$ at time step $t$, $\text{requested}(i,t)$ indicates whether the agent made any communication requests at step $t$, and $\alpha$, $\beta$, and $\lambda$ are tunable weights. The first term is a reward for visiting nodes, the second term is a penalty for overall average idleness, and the third term is a penalty for communication.

\section{Results}
\label{sec:qmas-results}
We present the results of the evaluation here, breaking down the results by specific aspects of our method and then showing overall performance on the motivating scenario, the patrolling problem. The results show the effectiveness of our method while also highlighting areas for future improvement.

\subsection{Prediction}
\label{sec:qmas-results-prediction}

The predictor is designed to operate by converting sparse trajectories of observations and communications into an estimate of the global state. We show this on a simple dynamics problem and compare the predictor's performance with a modified Kalman filter, as described in \cref{sec:qmas-toy-problem-kf}. The predictor outperforms the Kalman filter at almost all levels of observation probability (i.e. trajectory sparsity) in terms of absolute prediction error $\Delta_\text{prediction} = |\varprediction - \varstate|$ where $\varprediction$ is the prediction and $\varstate$ is the ground-truth state.

\begin{figure}[ht]
    \centering
    \includegraphics[width=0.8\linewidth]{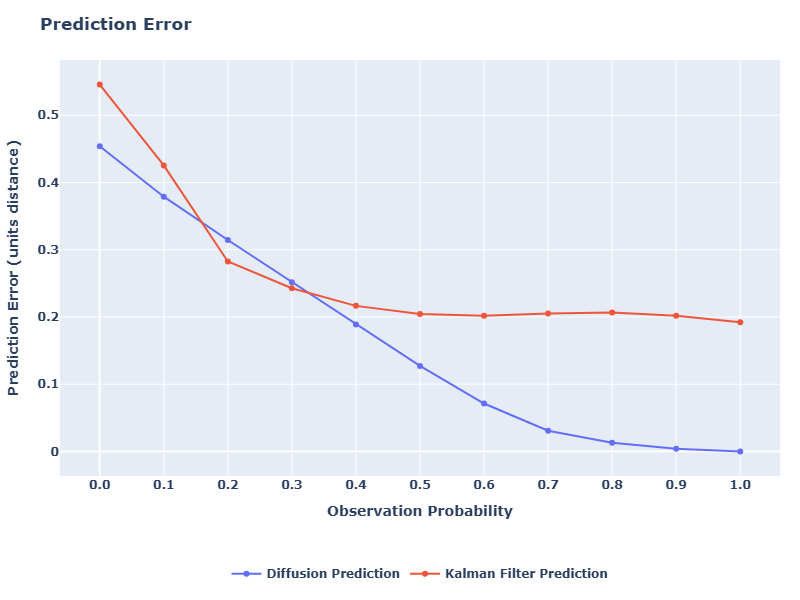}
    \caption{Comparison of absolute prediction error between the diffusion predictor and the KF predictor at multiple observation probabilities for the simple dynamics problem. The diffusion-based predictor outperforms the KF predictor, especially at the extremes of sparse and dense history trajectories.
    }
    \label{fig:qmas-result-prediction-tp-prediction}
\end{figure}

This may be seen in \cref{fig:qmas-result-prediction-tp-prediction}, which shows the prediction error of the two methods over a range of observation probabilities. When comparing prediction error between diffusion and KF methods as in \cref{fig:qmas-result-prediction-tp-prediction}, we do not input predicted state estimates to the policy. Rather, we provide the policy fully-observable ground truth while providing the predictor the partially-observable sparse history trajectory. By doing this, we ensure that the prediction method itself does not corrupt the comparison by impacting policy performance. This allows both policies to receive the exact same data throughout the experiment, enabling a one-to-one comparison of predictors.

\begin{figure}[ht]
    \centering
    \includegraphics[width=0.8\linewidth]{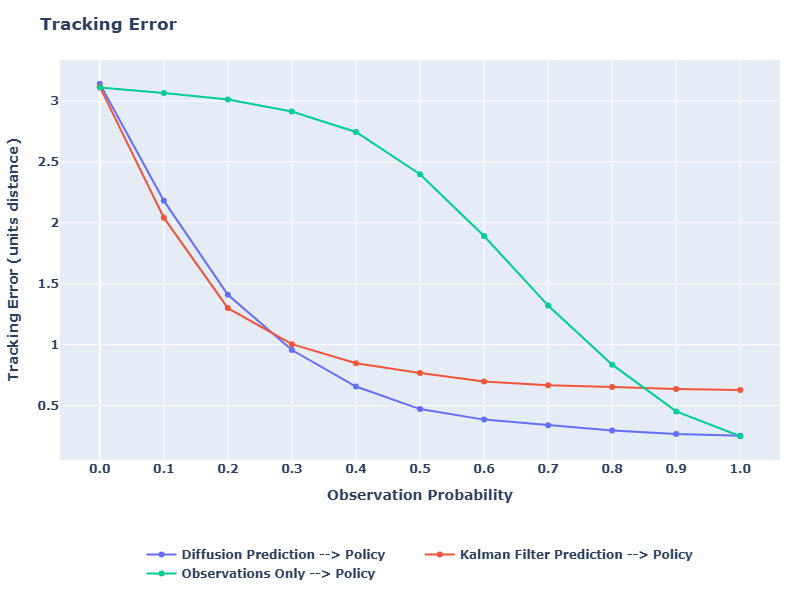}
    \caption{Comparison of tracking error between the policy fed by output of the diffusion predictor (blue) and the policy fed by output of the KF predictor (red) at multiple observation probabilities for the simple dynamics problem.  Green is the policy based purely on partial observations, with no predictor in the loop. The predictor shows a large improvement.
    }
    \label{fig:qmas-result-performance-tp-tracking}
\end{figure}

Furthermore, the policy which makes use of outputs from our predictor outperforms the policy which makes use of outputs from the Kalman filter, as seen in \cref{fig:qmas-result-performance-tp-tracking}, which shows the follower's tracking error against the leader
$\Delta_\text{tracking} = \|\varposition_\mathrm{f} - \varposition_\mathrm{l}\|_2$.

In both cases, the original partially-observable input to the policy is replaced by the output of the predictor, such that the policy receives a ``fully-observed'' prediction instead of the original partial observation. As seen in \cref{fig:qmas-result-performance-tp-tracking}, both prediction methods outperform the original partially-observable input, but the diffusion-based prediction method performs best overall.

\subsection{Results on the Motivating Scenario}
We now show performance of our method on the motivating scenario, the patrolling problem, which was described in \cref{sec:qmas-scenario}.
Performance is evaluated using both the ``average idleness'' and communication metrics described in that section.

\begin{figure}[ht]
    \centering
    \includegraphics[width=0.8\linewidth]{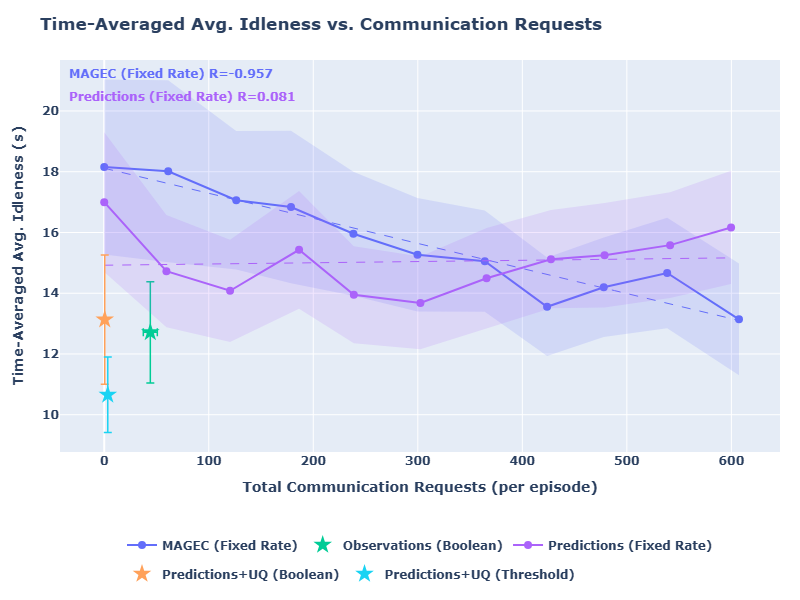}
    \caption{Effect of communication level on average idleness for the patrolling problem. Prediction with fixed-rate communication (purple) outperforms the MAGEC baseline (dark blue) at low communication levels: the baseline degrades as communication decreases while prediction is nearly unaffected. Stars are learned-strategy QMAS methods; shading and error bars are SEM.}
    \label{fig:qmas-result-performance-patrolling-idleness-avg-comms}
\end{figure}

We first perform a comparison of various QMAS configurations with the baseline methods. Some methods make use of fixed communication rates, while others make use of learned communication strategies. To make this comparison, we evaluate fixed-rate methods over a range of communication rates, while we only evaluate learned-strategy methods once. This may be seen in \cref{fig:qmas-result-performance-patrolling-idleness-avg-comms}, where lines represent the sweep over fixed-rate methods and individual stars represent the values for learned-strategy methods. These learned strategies, including Observations (Boolean), Predictions+UQ (Boolean), and Predictions+UQ (Threshold), each use fewer than 50 requests per episode, yet match or outperform the baseline, MAGEC, at its best setting of about 600 requests per episode. Prediction also helps at fixed rates: at low communication levels, Predictions (Fixed Rate) has lower average idleness than the MAGEC baseline.

\begin{figure}[ht]
    \centering
    \includegraphics[width=0.8\linewidth]{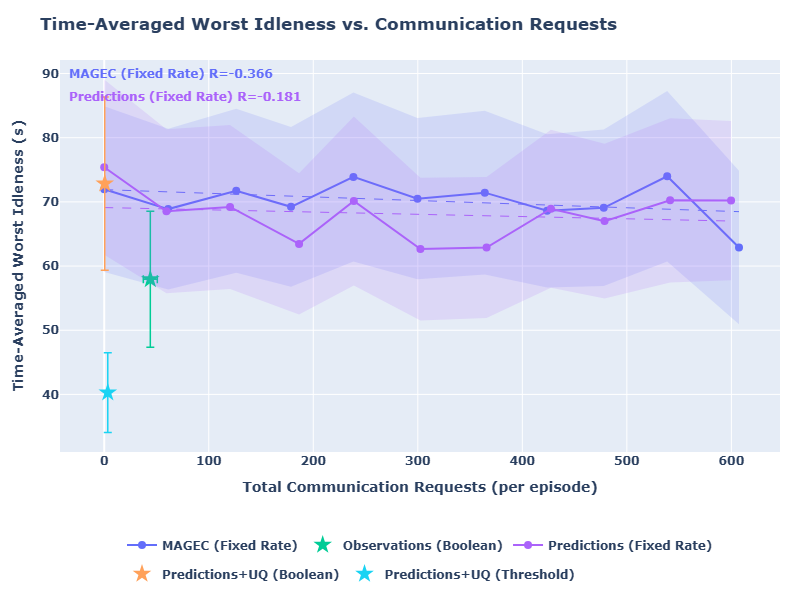}
    \caption{Effect of communication level on the worst idleness for the patrolling problem. The baseline and prediction-enabled fixed-rate communication strategies are shown as series, while stars indicate the performance of various learned-strategy communication (QMAS) methods. Shaded regions and error bars represent SEM.}
    \label{fig:qmas-result-performance-patrolling-idleness-worst-comms}
\end{figure}

\begin{figure}[ht]
    \centering
    \includegraphics[width=0.8\linewidth]{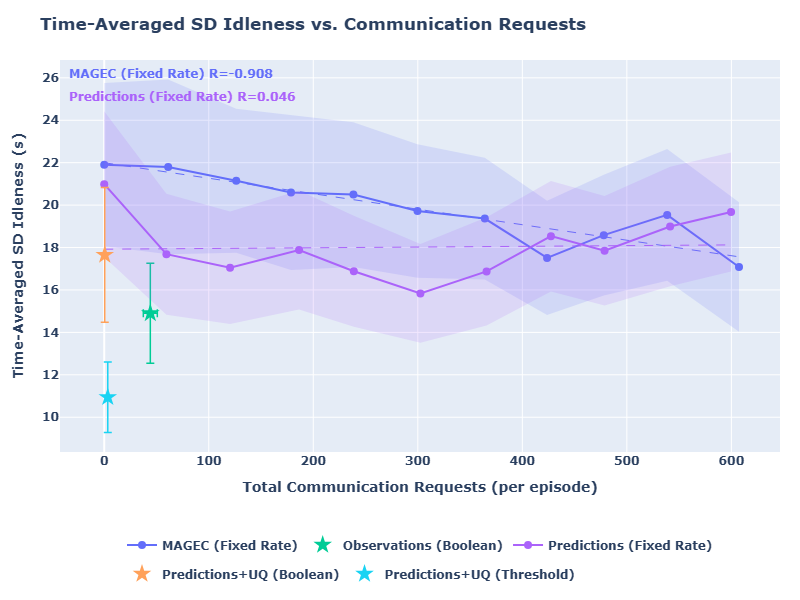}
    \caption{Effect of communication level on the standard deviation of idleness across nodes for the patrolling problem. Symbology is the same as in \cref{fig:qmas-result-performance-patrolling-idleness-worst-comms}.}
    \label{fig:qmas-result-performance-patrolling-idleness-std-comms}
\end{figure}

\cref{fig:qmas-result-performance-patrolling-idleness-avg-comms} also shows that prediction decreases the correlation of average idleness and communication level (R = 0.081 vs. -0.957 for the baseline)  while still improving performance.
This shows that prediction is successful in reducing communication dependency of the algorithm.
Further, \cref{fig:qmas-result-performance-patrolling-idleness-worst-comms,fig:qmas-result-performance-patrolling-idleness-std-comms} show that our method also results in both a lower worst and lower std. dev. of idleness times across all nodes, indicating an overall improvement in patrolling quality.

Among the learned strategies, Predictions+UQ (Threshold) can achieve the lowest average, worst, and standard deviation of idleness (\cref{fig:qmas-result-performance-patrolling-idleness-avg-comms,fig:qmas-result-performance-patrolling-idleness-worst-comms,fig:qmas-result-performance-patrolling-idleness-std-comms}) with the fewest requests. Predictions+UQ (Boolean) matches the average idleness of Observations (Boolean) with almost no communication, but does not improve worst idleness over the fixed-rate methods (\cref{fig:qmas-result-performance-patrolling-idleness-worst-comms}).

\begin{figure}[h]
    \centering
    \includegraphics[width=0.8\linewidth]{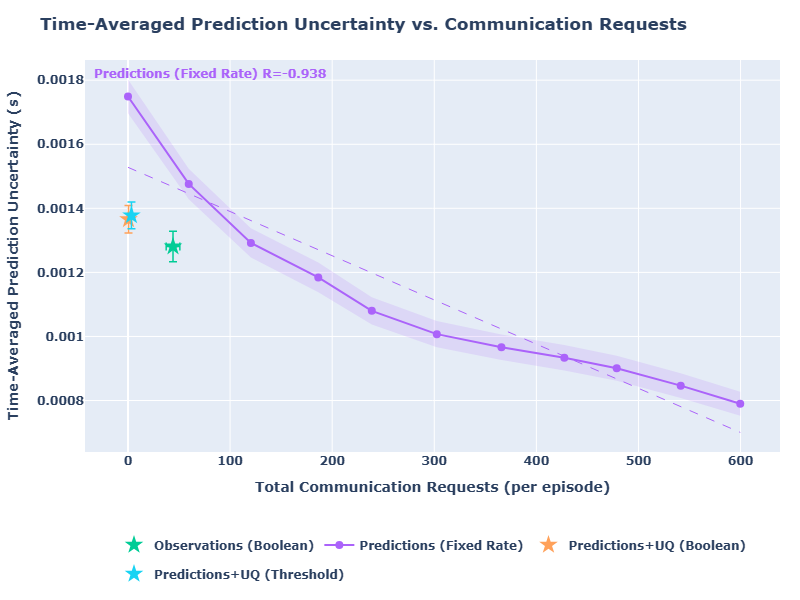}
    \caption{Mean quantified uncertainty vs. communication amount. As the fixed-rate method communicates more, the uncertainty level decreases.
    Mean uncertainty values are low because many state elements are a-priori known structural elements of the graph (\cref{sec:qmas-scenario}) with $0$ uncertainty.
    }
    \label{fig:qmas-result-performance-patrolling-uncertainty-comms}
\end{figure}

We also show in \cref{fig:qmas-result-performance-patrolling-uncertainty-comms} that as communication levels increase, the quantified uncertainty decreases. We show this by performing a sweep over communication rates for the prediction-only policy. Uncertainty is still quantified and plotted, but to remove any confounding effect is not actually provided to the policy.

Overall, prediction and UQ-based communication are shown to create an effective QMAS framework which enables coordination with minimal communication in partially observable scenarios.

\section{Conclusion}
We presented QMAS, a framework for decentralized coordination with minimal communication. Each agent runs a diffusion-based world model that estimates the global state from sparse local observations and received messages, quantifies its uncertainty with an ensemble, and uses both to decide ontic and communication actions. In evaluation, the diffusion-based prediction module handles sparse trajectories of observed and communicated data and outperforms the modified Kalman filter. The framework as a whole outperforms the baselines on the motivating problem in both idleness and communication level.

In future work, we will focus on improved learning of communication strategies, including what to communicate and to whom.

\balance

\begin{acks}
Thanks to Weihe Gao, Danah Ansari, and Tia Rice for experimental support.
\end{acks}

\bibliographystyle{ACM-Reference-Format}
\bibliography{refs,additional_refs}

\end{document}

%% file: commands.tex
\ifdef{\writingmode}{

}{

}

\newcommand{\avg}[1]{\bar{#1}}

\newcommand{\distribnormal}{\mathcal{N}}
\newcommand{\distribuniform}{\mathcal{U}}

\newcommand{\spaceaction}{A}
\newcommand{\spaceboolean}{\mathbb{B}}
\newcommand{\spacecommsaction}{C}
\newcommand{\spacecommslanguage}{M}
\newcommand{\spaceobservation}{\Omega}
\newcommand{\spacereal}{\mathbb{R}}
\newcommand{\spacestate}{S}

\newcommand{\varaction}{a}
\newcommand{\varactioncomms}{c}
\newcommand{\varautoregwindow}{W_\mathrm{AR}}
\newcommand{\varensemble}{e}
\newcommand{\varhorizon}{T}
\newcommand{\varmessage}[2]{m_{#1 \to #2}}
\newcommand{\varmessagesrx}[1]{\mathcal{M}_{#1}}
\newcommand{\varnetworkqos}{q}
\newcommand{\varobservation}{o}
\newcommand{\varposition}{x}
\newcommand{\varprediction}{\hat{s}}
\newcommand{\varrewarddiscount}{\gamma}
\newcommand{\varsharpness}{H}
\newcommand{\varstate}{s}
\newcommand{\vartrajectory}{\tau}
\newcommand{\vartrajectorywindow}{W}
\newcommand{\varuncertainty}{u}

\newcommand{\setagents}{\mathcal{A}}
\newcommand{\setnetworklinks}{\mathcal{L}}
\newcommand{\setvertices}{V}
\newcommand{\setedges}{E}

\newcommand{\vecnetwork}{\mathrm{Net}}

\newcommand{\fncomm}{\phi}
\newcommand{\fnobserve}{\mathrm{obs}}
\newcommand{\fnobservationprob}{O}
\newcommand{\fnpredictor}{f}
\newcommand{\fnreward}{R}
\newcommand{\fntransition}{P}
\newcommand{\fnuq}{\mathrm{uq}}
\newcommand{\fnvisibility}{\mathrm{vis}}

\newcommand{\varidleness}{\zeta}

\newcommand{\overlaid}{\oplus}
\DeclareMathOperator*{\argmin}{arg\,min} %